# GPTFF-metal: A machine learning interatomic potential for metals and alloys validated across multiple properties

*Jiangnan Zheng,*[1,2] *Tenglong Lu,*[1,3] *Fankai Xie,*[1] *Qingchen Li,*[3] *Yifan Huang,*[1] *Hanwen Kang,*[1] *Sheng Meng,* [1]* *Miao Liu,*[1,3]*

[1] Beijing National Laboratory for Condensed Matter Physics, Institute of Physics, Chinese Academy of Sciences, Beijing 100190, China

[2] School of Advanced Interdisciplinary Sciences, University of Chinese Academy of Sciences, Beijing 101408, China

[3] Dongguan Institute of Materials Science and Technology, Dongguan, Guangdong 523808, China

* E-mail: smeng@iphy.ac.cn, mliu@iphy.ac.cn

## Abstract

Building on the original GPTFF, we updated its architecture to develop GPTFF-metal, a metal-specific machine learning interatomic potential trained on over 24 million metal and alloy structures from Open Materials 2024 (OMat24). With approximately 1.22 million trainable parameters, it jointly predicts energies, atomic forces, and stresses. On an official OMat24 validation subset comprising 397,129 configurations spanning 56 metallic elements, the force-prioritized model achieves a force mean absolute error (MAE) of 78.9 meV $Å^{-1}$, while the model trained with equal energy and force weights achieves an energy MAE of 19.0 meV $atom^{-1}$. Predictions for selected systems generally agree with DFT or experimental references for elastic constants, phonon dispersions, lattice thermal conductivities, melting temperatures, and vacancy migration barriers. Trained on a large-scale dataset of metallic configurations, GPTFF-metal provides a domain-specific potential with accurate atomic-force predictions and high computational efficiency for simulating mechanical, thermal, and defect processes in metals and alloys.

## 1 Introduction

Metals and alloys are widely used in energy technologies, transportation, and advanced engineering equipment, and their in-service performance is closely related to elastic response, lattice vibrations, phase transformations, and defect migration. Molecular dynamics (MD) can track these processes, but its predictive capability depends on the interatomic potential. The embedded-atom method (EAM) describes many-body interactions through the local electron density, while the modified embedded-atom method (MEAM) further incorporates angular dependence [1–2]. Both methods are suitable for large-scale simulations, although their analytical functional forms and fitting datasets limit their descriptions of complex alloys and nonequilibrium environments. Density functional theory (DFT) provides reference energies and atomic forces, but its direct application to large systems over long timescales is computationally demanding. Machine learning interatomic potentials (MLIPs) balance accuracy and efficiency by fitting first-principles data. Their development has progressed from high-dimensional neural network potentials, Gaussian approximation potentials, moment tensor potentials, and Deep Potential [3–6] to rotationally equivariant models such as NequIP and MACE [7–8], and to M3GNet, CHGNet, and GPTFF for diverse inorganic materials [9–11].

Early MLIPs for metals were developed to describe mechanical behavior and phase transformations in specific chemical systems. Szlachta et al. and Dragoni et al. used Gaussian approximation potentials to investigate screw-dislocation glide in tungsten and lattice vibrations and defects in body-centered cubic iron, respectively [12–13]. Jinnouchi et al. employed on-the-fly learning to identify configurations requiring additional DFT calculations and predict melting points for materials including aluminum [14]. In binary alloys, studies of Ni–Mo and Ag–Pd extended validation to competing phases and phase diagrams across compositions [15–16], while potentials for NiTi and Cu–Zr addressed martensitic transformations and local environments in crystalline and glassy phases, respectively [17–18].

As the focus expanded to engineering alloys and multi-principal-element alloys, the complexity of chemical environments became central to potential development. In multicomponent alloys, both the elemental identities of neighboring atoms and their spatial arrangements can vary, making configurational sampling more challenging. A deep potential for Al–Cu–Mg covered the full composition range of this system, and subsequent studies incorporated solute clusters and precipitate interfaces into training data for aluminum alloys. Potentials for Fe–Cr–Ni were evaluated for stacking faults and grain boundaries [19–21]. Studies of NbMoTaW, MoNbTaVW, and CrCoNi further connected dislocation motion, defect segregation, and short-range order with local composition [22–24].

To broaden chemical coverage, Song et al. trained UNEP-v1 on elemental and binary configurations of 16 metals and applied it to multicomponent alloys. This potential was subsequently used to calculate the lattice thermal conductivities of the 16 elemental metals [25–26]. Li et al. developed a domain-specific potential covering 53 metallic elements to investigate negative thermal expansion in Ti–Nb and grain-boundary segregation in NbTaMoW, and further trained it to study precipitation in Al–Cu [27]. These advances indicate that elemental coverage, local-environment sampling, and dynamical reliability must be considered together. Three interrelated challenges remain. First, broad elemental coverage does not necessarily ensure consistent accuracy across chemically disordered, defective, and high-temperature configurations, and some applications require additional training. Second, average test-set errors may not correlate with the accuracy of target properties, as observed in studies of short-range order [28]. Targeted sampling of local chemical environments has improved predictions across alloy compositions [29], while synthetic liquidlike configurations have improved simulation stability in liquid metals [30]. By comparing four types of MLIPs across 43 elemental metals, Geng et al. found a pronounced element dependence in the difficulty of fitting atomic forces [31]; some earlier universal potentials also exhibit systematic softening [32]. Finally, large-scale simulations require a balance between accuracy, stability, and computational cost. In the systems examined by Shuang et al., GRACE-FS showed favorable average accuracy and finite-temperature stability, whereas UNEP-v1 provided faster inference [33].

A central challenge for large-scale simulations of metals and alloys is therefore to describe atomic forces accurately across local environments while maintaining computational efficiency. Lattice vibrations depend on the response of atomic forces to small displacements near equilibrium, whereas melting and vacancy migration also involve solid–liquid interfaces and local rearrangements along migration pathways. Describing these processes requires training data that include both near-equilibrium crystals and nonequilibrium configurations. Open Materials 2024 (OMat24) comprises more than 110 million DFT calculations, including configurations generated through lattice perturbations, structural relaxation, and ab initio molecular dynamics, providing a basis for learning atomic forces in different local environments [34]. Here, we selected metal and alloy configurations from OMat24 and trained the domain-specific GPTFF-metal potential using the publicly available updated GPTFF architecture [11,35]. With approximately 1.22 million parameters, the model combines smooth local geometric representations, local attention, and an atomwise energy sum to jointly learn energies, forces, and stresses, to accurately describe local atomic forces in metals with relatively few parameters. To address different applications, we trained two sets of model weights within the same architecture and evaluated elastic properties, lattice dynamics and thermal transport, melting, and defect migration against experimental or DFT references. This large-scale training on metallic configurations yields low atomic-force errors, while complementary tests of physical properties assess the model's performance in practical applications, providing a targeted computational tool for atomistic simulations of metals and alloys.

# 2 Methods

## 2.1 Construction and partitioning of the metal and alloy dataset

Periodic metal and alloy configurations were selected from OMat24 according to their elemental compositions, retaining the DFT total-energy, atomic-force, and stress labels. The resulting dataset contains 27,535,851 configurations, including elemental metals and binary to quinary alloys, with ternary and quaternary alloys accounting for the majority. Individual configurations were partitioned using a random seed of 42 into a training pool of 24,302,241 configurations (88.26%), an internal validation set of 1,338,152 configurations (4.86%), and an internal test set of 1,895,458 configurations (6.88%). During training, configurations were sampled from the training pool to update the model parameters. The internal validation set was used for model selection, and the internal test set was used to evaluate the final model weights.

An additional evaluation set was constructed from metallic configurations in 11 sampling subsets of the official OMat24 validation set. After restricting the configurations to a common set of elements and checking their labels, this set comprised 397,129 configurations containing 56 elements. Energy errors were calculated from the per-atom energies with equal weight assigned to each configuration. Force errors were weighted equally over all Cartesian components, and stress errors were evaluated over the six independent components of the symmetric stress tensor. An overlap audit identified 1,259 configurations geometrically equivalent to configurations in the upstream dataset, including 916 that matched the training pool. After all matching configurations were removed, the errors were recalculated on the remaining 395,870 configurations to ensure the independence of the external validation set.

## 2.2 Model architecture and training

Building on the original GPTFF framework [11], we developed GPTFF-metal with an updated graph neural network architecture and trained it on metal and alloy configurations selected from OMat24. The implementation is now publicly available in the GPTFF2 repository [35]. Periodic crystals are represented as graphs, with atoms as nodes, neighboring atom pairs within a cutoff radius as edges, and pairs of bonds sharing a central atom providing three-body geometric information.

Relative to the original GPTFF, the architecture incorporates three principal changes. First, cell-wide Transformer attention is replaced by local multi-head attention over neighboring atoms within a cutoff radius. Each interaction block updates edge features through three-body and pair interactions before aggregating neighboring contributions to update atomic features. The attention weights depend on atomic, edge, and radial features, and the aggregated messages are further modulated by local radial-density and continuous coordination features. Second, bond-angle cosines are expanded in Legendre polynomials, while smooth cutoff functions are applied to the Bessel radial representation and attention weights. Third, individual atomic energy contributions are predicted before summation, replacing the nonlinear readout of pooled crystal features. Together, these changes provide local, environment-dependent atomic representations and an extensive total-energy formulation.

Starting from the public MatPES configuration, we increased both the atomic and edge feature dimensions from 64 to 128 and the number of attention heads from 4 to 8, while using 3 interaction blocks. Nine basis functions were used for each of the radial and angular expansions, with cutoff radii of 5.0 and 4.0 Å for pair and three-body interactions, respectively. The resulting model contains 1,218,460 trainable parameters. The original GPTFF aggregates atomic features over the entire unit cell before predicting the energy. Here, we retained the atomwise energy summation used in the develop implementation. Fixed elemental reference energies were fitted by linear least squares using the elemental atom counts and DFT total energies of the training configurations. The network then learned energy corrections arising from the local atomic environments. The total energy is expressed as

$$E = \sum_{i=1}^{N} \left[ E_{ref}(Z_i) + \Delta E_i \right]$$

where $N$ is the number of atoms, $Z_i$ is the atomic number of atom $i$, $E_{ref}$ is the reference energy of the corresponding element, and $\Delta E_i$ is the environment-dependent energy correction. Atomic forces are obtained as the negative gradient of the total energy with respect to the atomic coordinates.

We first trained a baseline model with equal weights for the energy and force losses. The AdamW optimizer was used with a weight decay of $10^{-4}$, and the Huber losses for per-atom energies, force components, and stress components were combined with weights of 1:1:0.1. The initial training stage comprised 100 epochs, with the learning rate increasing from $7 \times 10^{-5}$ to $7 \times 10^{-4}$ over a 3-epoch warm-up, followed by cosine decay. Training was then continued for 10 and 5 epochs at initial learning rates of $1 \times 10^{-5}$ and $2 \times 10^{-6}$, respectively. The model with the lowest internal-validation energy MAE was selected for the phonon, lattice thermal conductivity, and vacancy migration barrier calculations.

Atomic relaxation under small strains and solid–liquid coexistence MD simulations both require repeated evaluations of atomic forces. To improve force accuracy, we randomly reinitialized a model with the same architecture and data partition and set the loss weights to 1:10:0.1. The learning rate increased from $7 \times 10^{-5}$ to $7 \times 10^{-4}$ over a 6-epoch warm-up and subsequently followed a cosine decay schedule. The model with the lowest force MAE on the internal validation set was selected for the elastic-property and melting-point calculations. We adapted the data-processing and training pipeline of the public develop implementation to support large-scale training. Precomputed crystal graphs and their corresponding energy, force, and stress labels were stored in sharded HDF5 files and loaded on demand. This approach avoids loading the entire dataset into memory and reduces the overhead of repeated graph construction. Both models were trained using data parallelism across 3 GPUs, with each GPU processing a separate batch and gradients synchronized before parameter updates. Hereafter, the two sets of trained model weights are denoted by their energy-to-force loss-weight ratios, 1:1 and 1:10.

# 3 Results and discussion

## 3.1 Model performance

We evaluated the two GPTFF-metal models against the same DFT reference energies and forces for each configuration. On the internal test set, changing the energy-to-force loss weights from 1:1 to 1:10 reduced the force MAE from 69.5 to 61.5 meV $Å^{-1}$ and increased the per-atom energy MAE from 15.9 to 26.6 meV $atom^{-1}$. The same trend held on the metallic subset of the official OMat24 validation set (Fig. 1), where the force MAE decreased from 88.7 to 78.9 meV $Å^{-1}$ and the energy MAE increased from 19.0 to 27.7 meV $atom^{-1}$. The binned error profiles in Fig. 1 show lower energy errors for the 1:1 model and lower force errors for the 1:10 model across the plotted reference-value ranges. For both models, the predicted-force distributions are concentrated near zero.

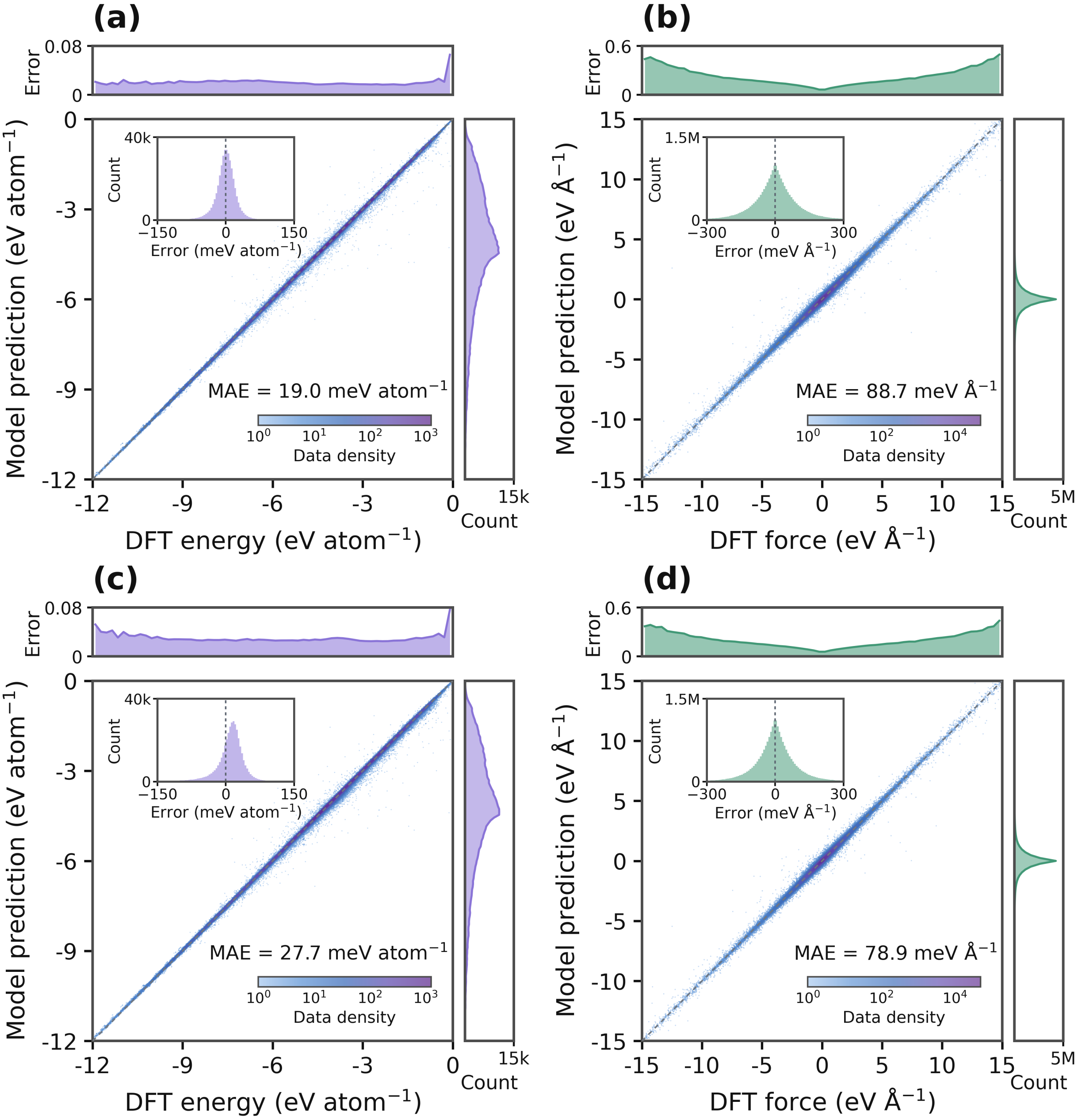

**Fig. 1 Energy and force predictions compared with DFT references.** Panels (a, b) and (c, d) show the 1:1 and 1:10 models, respectively. Panels (a, c) show per-atom energies, and (b, d) show Cartesian force components. Colors indicate local data density. Upper profiles show binned MAEs (eV atom$^{-1}$ or eV Å$^{-1}$); right-hand distributions show predicted-value counts. Insets show signed errors (prediction minus DFT, in meV atom$^{-1}$ or meV Å$^{-1}$).

## 3.2 Applications to metals and alloys

### 3.2.1 Elastic constants of elemental metals and ordered alloys

Elastic constants under small strains depend on the stress response after atomic relaxation. We therefore used the 1:10 model, which has lower atomic-force errors, to accurately determine equilibrium atomic positions in strained cells for the comparison across models. To assess whether force accuracy translates into an accurate description of the response to small strains, we compared the independent elastic constants of Fe, Ni, Nb, Mo, W, Ti, Zr, Pd, Pt, and the ordered intermetallic compounds NiAl (CsCl-type B2 structure) and $Ni_3Al$ ($Cu_3Au$-type $L1_2$ structure). These 11 materials provide 37 independent components and include body-centered cubic, face-centered cubic, hexagonal close-packed, and ordered structures. Experimental values from the literature were used as references, retaining the respective measurement or extrapolation temperatures [36–44] (Table S1).

As shown in Fig. 2a, the 1:10 model achieves an MAE of 14.43 GPa and a mean absolute percentage error (MAPE) of 10.62%, indicating low overall prediction errors. To compare accuracy and computational cost, we evaluated the elastic constants and inference times of GPTFF-metal and eight publicly available models through the Atomic Simulation Environment (ASE) interface, using the same materials and hardware [9–10,45–49]. For each material, the absolute errors of its independent elastic constants were first averaged; these material-specific errors were then averaged with equal weights. This assigns the same weight to cubic and hexagonal crystals, despite the larger number of independent components in the latter. All timing measurements were performed on a single NVIDIA A100 GPU. Each call evaluated one structure containing 16 or 32 atoms and returned the energy, forces, and stress simultaneously; repeated measurements were performed for every material. The inference speed on the horizontal axis of Fig. 2 is $1000/t$ evaluations $s^{-1}$. For Fig. 2b, the median latencies of the 11 materials were first averaged with equal weights and then converted to this inference speed.

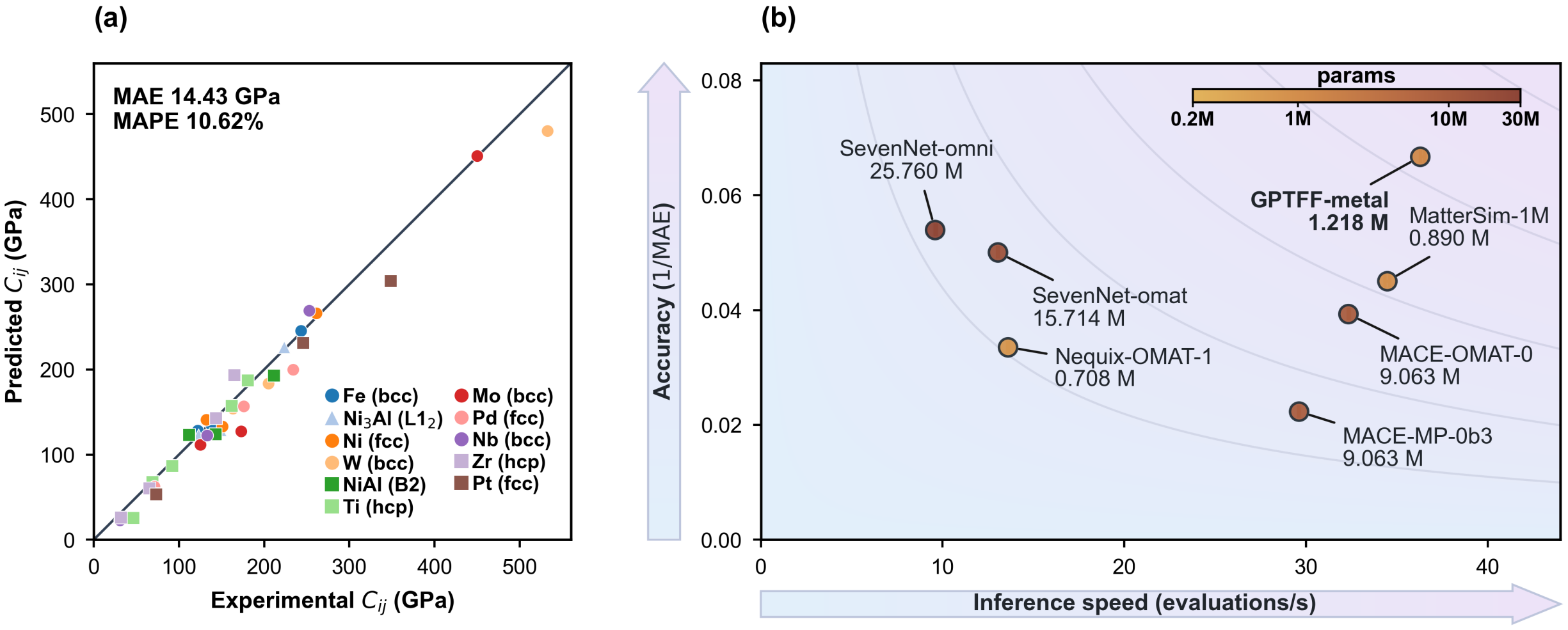

**Fig. 2 Accuracy of elastic-constant predictions and inference speed of GPTFF-metal and publicly available MLIPs.** (a) Elastic constants of 11 materials compared with experimental references; the diagonal line denotes agreement between prediction and reference. (b) The seven models that yield valid elastic responses for all 11 materials. The horizontal axis gives the number of single-structure evaluations per second, with energy, forces, and stress calculated simultaneously in each evaluation. The vertical axis is the reciprocal of the elastic-constant MAE ($GPa^{-1}$); positions toward the upper right indicate faster inference and lower errors.

GPTFF-metal lies toward the upper right of Fig. 2b. Among the seven models that yield valid elastic responses for all 11 systems, it achieves both the lowest material-averaged MAE and the highest inference speed. Its elastic-constant error is 41.07% lower than that of MACE-OMAT-0, demonstrating a marked accuracy advantage over this larger model in the present benchmark. Compared with SevenNet-Omni, GPTFF-metal reduces the elastic-constant error by 19.06% and provides 3.78 times the single-structure evaluation speed with approximately one twenty-first of the parameters, offering a favorable combination of accuracy and speed. The Ti results show the same advantage. For the 16-atom Ti cell, GPTFF-metal achieves an MAE of 7.72 GPa at 38.73 evaluations $s^{-1}$, achieving both the highest speed and the lowest error among the eight models with valid elastic responses (Fig. S1). M3GNet does not pass the elastic-response validity check. These results demonstrate the advantages of GPTFF-metal in both accuracy and computational speed.

### 3.2.2 Phonon dispersions and lattice thermal conductivity

The 1:1 model was used to calculate phonon dispersions and lattice thermal conductivities to assess whether the baseline model trained with equal energy and force weights could accurately predict second- and third-order force constants from the force changes induced by small displacements. Using identical DFT-relaxed structures, the forces resulting from finite displacements of 0.03 Å were calculated with DFT and the 1:1 model. The energy convergence threshold for static DFT calculations was $10^{-8}$ eV. Harmonic phonon dispersions were obtained from the second-order force constants. The third-order force constants were then used in phono3py to solve the phonon Boltzmann transport equation within the relaxation-time approximation [50–51]. A 15 × 15 × 15 $q$-point mesh was used, and scattering by naturally occurring isotopes was included. The same reference structures and force constants were used at 100, 300, 500, and 700 K; Fig. 3a presents the results at 300 K. The temperature-dependent lattice thermal conductivities are shown in Fig. S2.

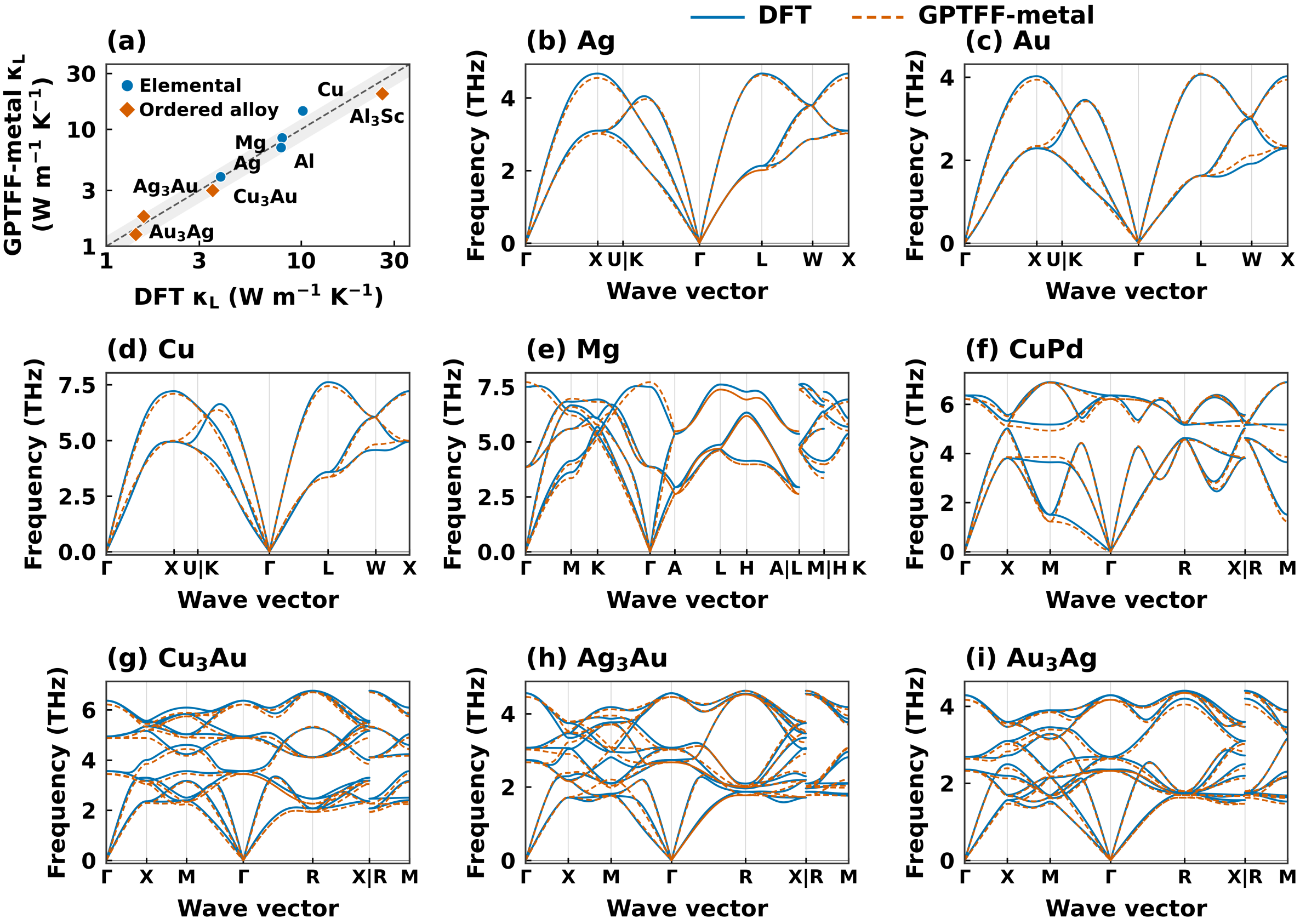

**Fig. 3 Comparison of lattice thermal conductivities and phonon dispersions with DFT.** (a) Lattice thermal conductivities of eight materials at 300 K; the gray band indicates a ±20% range relative to DFT. (b–i) Phonon dispersions of Ag, Au, Cu, Mg, CuPd, $Cu_3Au$, $Ag_3Au$, and $Au_3Ag$, respectively.

Among the eight thermal-transport systems shown in Fig. 3a, six have lattice thermal conductivities within ±20% of the DFT reference values at 300 K. The MAPE, with equal weight assigned to each material, is 15.52% across the eight systems. The relative deviations for Ag and Mg are only +1.95% and +5.60%, respectively, while those for the alloys $Cu_3Au$, $Ag_3Au$, and $Au_3Ag$ are −14.54%, +15.96%, and −10.91%, respectively. These results indicate good overall accuracy in predicting lattice thermal conductivity.

For the eight representative systems shown in Fig. 3b–i, GPTFF-metal reproduces the main DFT phonon branches and their wave-vector dependence well, with a material-averaged phonon-frequency MAE of 0.0898 THz. The frequency MAEs for Ag and Au are 0.0561 and 0.0523 THz, respectively. For the ordered alloys $Ag_3Au$ and $Au_3Ag$, which contain multiple phonon branches, the MAEs remain as low as 0.0539 and 0.0512 THz, respectively. These results demonstrate that the model captures how local chemical environments affect lattice vibrations. With a single set of model weights, GPTFF-metal describes harmonic vibrations in these representative systems and predicts lattice thermal conductivities close to the DFT values for most of them.

### 3.2.3 Solid–liquid coexistence and melting points of pure metals

The solid–liquid coexistence method places solid and liquid phases in contact within the same simulation cell and determines the melting point at equilibrium coexistence by monitoring the growth or melting of the solid phase [52]. Because solid–liquid interface migration is driven by atomic forces over successive time steps, the 1:10 model, which has a lower validation force error, was selected for the high-temperature dynamical simulations. In the Al and Cu coexistence simulations, the periodic supercells contained two {100} solid–liquid interfaces arranged along the [001] direction, with 2,592 and 3,456 atoms for Al and Cu, respectively (Fig. 4a). After preparing the two-phase configurations, the atomic constraints and auxiliary biases were removed. The lateral dimensions were held fixed, while the cell length normal to the interfaces was allowed to vary. A local structural order parameter was used to track the interfaces, with positive interface motion defined as growth of the solid phase.

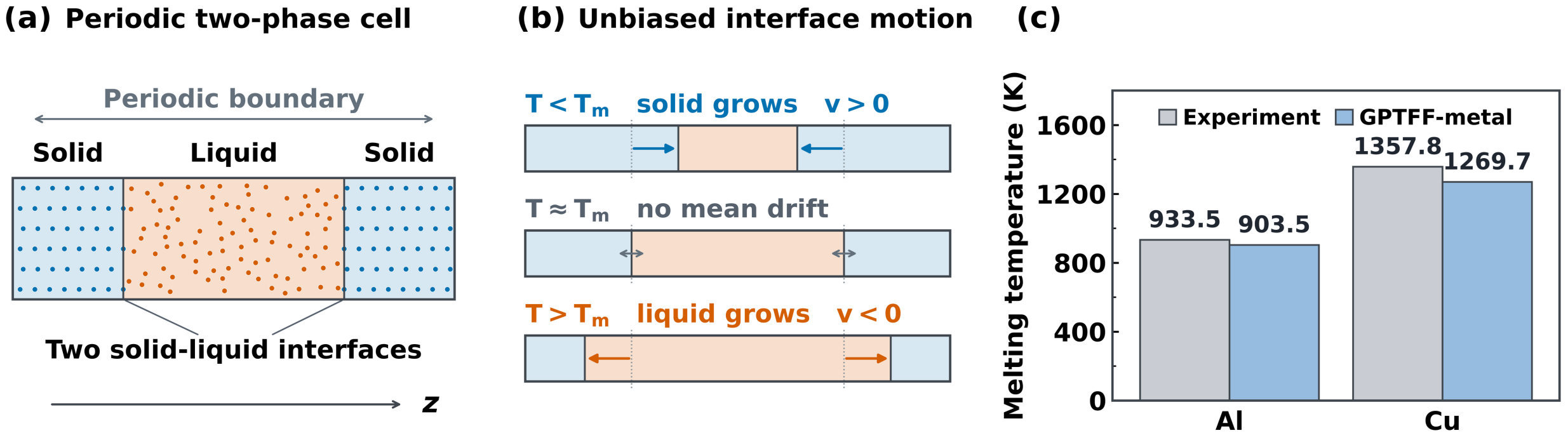

**Fig. 4 Solid–liquid coexistence method and comparison of Al and Cu melting points with experiment.** (a) A periodic solid–liquid–solid supercell arranged along the interface normal, containing two solid–liquid interfaces. (b) The solid grows below the melting point, whereas the liquid grows above it; the mean net interface drift approaches zero near the melting point. (c) Gray bars show experimental references, and blue bars show finite-system melting-temperature estimates from the 1:10 model. Values above the bars are in kelvin.

Following the criterion in Fig. 4b, the melting point was estimated as the temperature at which the mean interface velocity crosses zero. GPTFF-metal gives melting temperatures of 903.5 and 1269.7 K for Al and Cu, respectively, which are 3.2% and 6.5% below the near-ambient-pressure experimental values of 933.5 and 1357.8 K [53] (Fig. 4c). The model reproduces both the magnitudes of the melting temperatures and the higher melting point of Cu relative to Al, supporting its use in solid–liquid coexistence simulations containing thousands of atoms. Results for individual trajectories and the corresponding fits are provided in Fig. S3. These results show that GPTFF-metal can describe crystalline, liquid, and solid–liquid interfacial environments within a single model, support high-temperature coexistence simulations with thousands of atoms, and predict melting temperatures in reasonable agreement with experiment, demonstrating its applicability to finite-temperature phase transformations.

### 3.2.4 Vacancy migration barriers in Al–Cu

Vacancy migration barriers depend on the energy differences between saddle points and endpoints, while path optimization also relies on atomic forces. We therefore used the 1:1 baseline model, which balances energy and force accuracy and was selected according to its validation energy error. Vacancy migration paths in 31-atom periodic supercells were optimized using the climbing-image nudged elastic band (CI-NEB) method, and reference energies were obtained by recalculating individual configurations along the converged DFT paths using more stringent DFT settings [54]. Each MLIP independently optimized the endpoints and intermediate images with a force convergence threshold of 0.020 eV $Å^{-1}$. The DFT paths contained 7 intermediate images for Al–Cu and 9 for pure Al. Forward and reverse barriers were calculated as the energy differences between the saddle point and the respective endpoints of each path.

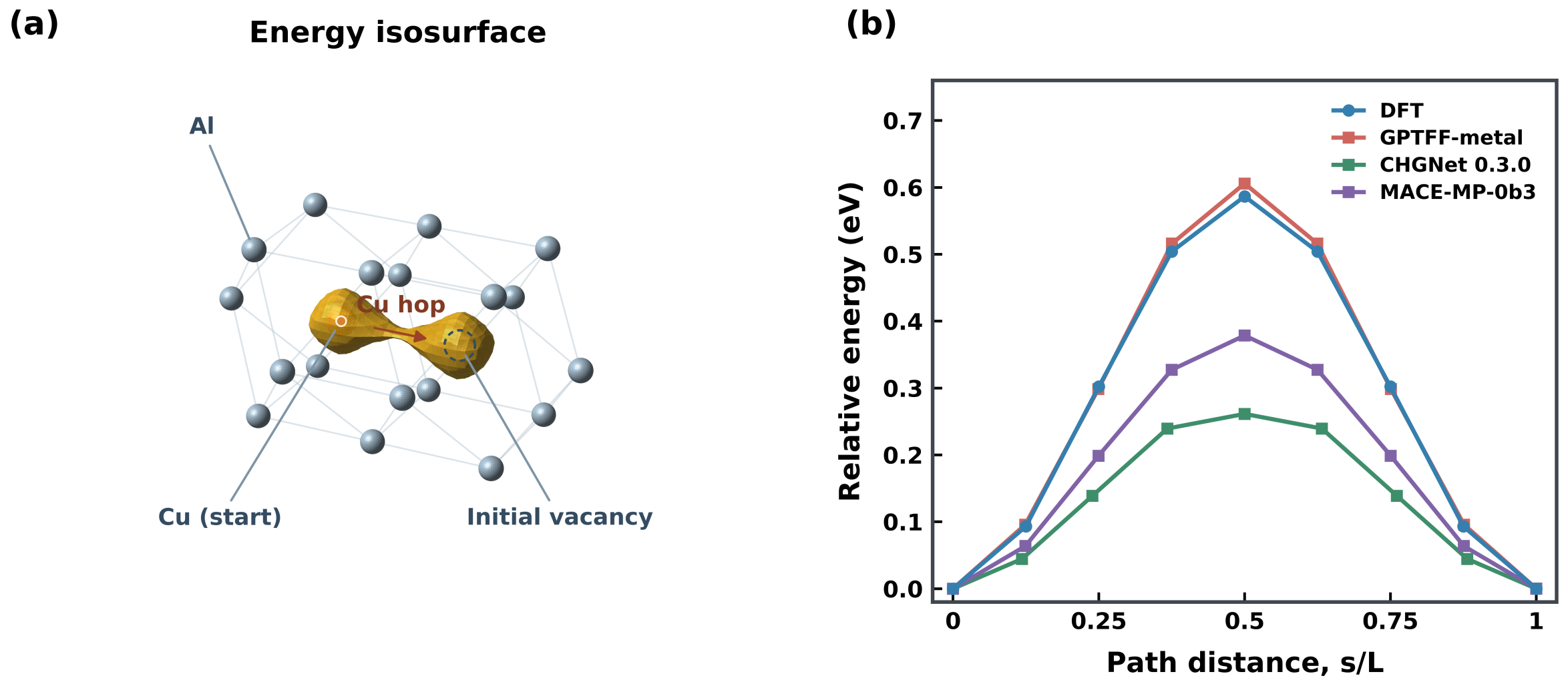

**Fig. 5 Cu–vacancy exchange in $Al_{30}Cu$ under −1% isotropic linear strain.** (a) GPTFF-metal energies sampled at 4,732 Cu positions while keeping the Al framework fixed. (b) Comparison of migration energy profiles obtained using DFT (blue), GPTFF-metal (red), CHGNet 0.3.0 (green), and MACE-MP-0b3 (purple). Each energy profile is referenced to its own initial state, and the reaction coordinate is the normalized cumulative path length in the $3N$-dimensional coordinate space.

Fig. 5a illustrates the local energy landscape for Cu–vacancy exchange using an energy isosurface calculated with the Al framework held fixed. As shown in Fig. 5b, the Al–Cu migration energy profile predicted by GPTFF-metal agrees well with DFT. The forward barrier is 0.6059 eV, close to the DFT reference of 0.5866 eV. The MAE averaged over the forward and reverse barriers is only 19.2 meV, substantially lower than the values of 325.3 meV for CHGNet 0.3.0 and 208.1 meV for MACE-MP-0b3. This indicates an accurate description of the local defect environment in the alloy, with more accurate barrier predictions than MACE-MP-0b3 despite using substantially fewer parameters. For Cu–vacancy exchange under −1% and +1% isotropic linear strains, the barrier differences between the compressive and tensile states are 0.131 eV for DFT and 0.107 eV for GPTFF-metal, showing that the model reproduces the higher migration barrier under compression. For the 31-atom periodic cell of pure Al (Fig. S4), the forward/reverse barrier MAE decreases further to 11.5 meV, substantially lower than the values of 401.9 meV for CHGNet 0.3.0 and 107.4 meV for MACE-MP-0b3, demonstrating high predictive accuracy for vacancy migration in an elemental metal. These results show that GPTFF-metal accurately describes migration barriers in the pure metal and alloy systems examined and captures the strain dependence of the alloy barriers, providing a reliable potential-energy description for studying vacancy migration in metals and alloys.

# 4 Conclusion

In this work, we developed GPTFF-metal, a domain-specific potential with approximately 1.22 million parameters, using the publicly available updated GPTFF architecture and an OMat24 training pool of metallic configurations. On a metallic subset of the official validation set containing nearly 400,000 configurations, the force-prioritized model achieves an atomic-force MAE of 78.9 meV $Å^{-1}$, while the equally weighted model achieves a per-atom energy MAE of 19.0 meV $atom^{-1}$. The two sets of model weights offer complementary choices for applications emphasizing local atomic forces or configurational energies.

GPTFF-metal describes the elastic response, lattice vibrations, and lattice thermal transport of the metals and alloys examined and predicts melting temperatures of pure metals and vacancy migration barriers in Al-based systems in close agreement with the reference values. In the comparison across 11 materials, its elastic-constant error is approximately 19% lower than that of SevenNet-Omni, while its single-structure evaluation speed on the same GPU is 3.78 times that of SevenNet-Omni. Trained on a large-scale dataset of metallic configurations and validated across multiple physical properties, GPTFF-metal provides an efficient, domain-specific interatomic potential with accurate atomic-force predictions for atomistic simulations of metals and alloys, enabling mechanical-property screening of candidate materials and simulations of high-temperature and defect processes.

## Data and code availability

The OMat24 dataset is publicly available [34]. The GPTFF2 model architecture and code are available at https://github.com/atomly-materials-research-lab/GPTFF2. The pretrained GPTFF-metal model weights and configuration files are available at https://github.com/atomly-materials-research-lab/GPTFF2/tree/main/pretrained/OMAT24-Metal. The Supplementary Information provides the conditions associated with the elastic-constant reference data, lattice thermal conductivity results for the individual systems, data from individual trajectories used for the melting-point fits, and the vacancy migration energy profiles in pure Al.

## Acknowledgements

This research is supported by the Strategic Priority Research Program of the Chinese Academy of Sciences, Grant No. XDA0680200, and National Key R&D Program of China (Grant No. 2024YFF0508500).

## Author contributions

S.M. and M.L. conceived and supervised the project. J.Z. curated the dataset, trained the models, and conducted the application studies. T.L. updated the model architecture. F.X. developed the original GPTFF model. Q.L., Y.H., and H.K. assisted with the application studies. J.Z. and M.L. drafted the manuscript. All authors discussed the results and approved the final version of the manuscript. The authors declare no competing financial interests or personal relationships that could have appeared to influence the work reported in this paper.